\documentclass[12pt,letterpaper]{article}
\usepackage{geometry}
\usepackage{graphicx}
\usepackage{authblk}
\usepackage{subcaption}
\usepackage[authoryear,round]{natbib}
\usepackage{booktabs}
\usepackage{placeins}
\usepackage{xcolor} 

\setcitestyle{aysep={},notesep={; }}
\title{\textbf{Revisiting the Ephemeris of WASP-52b Using an Extended Transit Timing Baseline}}

\author{Kunwoo Yoon}
\affil{Thomas Jefferson High School for Science and Technology 6560 Braddock Rd, Alexandria, VA 22312, USA; kunwoojy@gmail.com}

\date{\today}

\begin{document}

\maketitle
\textbf{Subject Keywords}

Planets, Extrasolar; Photometry, CCD; Remote Observing; Period Analysis, Period Changes; Statistical Analysis; Catalogues, Databases, Surveys

\begin{abstract}
WASP-52b is a well-studied hot Jupiter for which orbital decay has been proposed based on transit timing observations. This study reexamines published orbital ephemerides by extending the transit timing baseline through 2025. Four new transit light curves were obtained using the MicroObservatory network, and the mid-transit times were determined using nested sampling. These new observations were combined with archived mid-transit times from the Exoplanet Transit Database to evaluate the previously published quadratic and linear ephemerides. Applying the published quadratic ephemeris to the extended dataset produced larger O--C (Observed - Calculated) residuals than the published linear ephemeris (mean absolute error (MAE) = 0.00450 days versus MAE = 0.00199 days) with high $\chi^2_{\mathrm{red}}$ values ($\approx170$ for quadratic, $\approx30$ for linear), indicating neither model adequately describes the extended dataset. New linear and quadratic ephemerides were therefore fit using ordinary unweighted least-squares, inverse-uncertainty weighting, and Huber loss regression, with parameter uncertainties estimated via 50,000 bootstrap resamplings. While the refitted models fit substantially better, all maintain an inflated $\chi^2_\mathrm{red}\approx16.5$, and the significance of the quadratic coefficient and model preference was sensitive to the uncertainty handling method used, ranging from a relatively small Bayesian Information Criterion (BIC) difference $(\Delta \mathrm{BIC}\approx2.7)$ from unweighted least-squares, to $(\Delta \mathrm{BIC}\approx-53)$ from inverse-uncertainty weighting. This sensitivity is consistent with a known limitation in the Exoplanet Transit Database (ETD), in which uncertainties are underestimated. In this extended analysis, the strength of the decay signal heavily depends on how these uncertainties are handled, indicating that current evidence for orbital decay in this system is not yet conclusive.

\end{abstract}

\section{Introduction}
Exoplanet research has grown rapidly over the past three decades, with more than 6,300 confirmed exoplanets as of 2026 \citep{nasa}. As observational baselines lengthen, uncertainties in orbital ephemerides increase, necessitating periodic refinement to maintain accurate transit predictions \citep{zellem}. Transit photometry provides the precise mid-transit times required to refine these ephemerides and constrain orbital parameters \citep{winn}. Additionally, precise transit timing observations can show deviations from a constant orbital period, which may be the result of gravitational perturbations by other bodies or long-term changes in the orbital period \citep{agol}.

One promising target for investigating long-term orbital period trends is WASP-52b. WASP-52b is a hot Jupiter with a short orbital period of approximately 1.75 days \citep{hebrard}. Due to its short period and extensive transit observations, WASP-52b has become a well-studied exoplanet, making it ideal for long-term ephemeris studies. \cite{salisbury_etal_2021} derived new linear and quadratic ephemerides for WASP-52b and found that the quadratic ephemeris was consistent with possible orbital decay. In addition, they predicted that further transit observations following 2021 would be able to differentiate between the two models. Following their work, \cite{talafha} analyzed additional transit observations up to 2023, using the published linear and quadratic ephemerides as reference solutions to assign epochs and derive orbital periods from the measured mid-transit times. They found that the orbital periods derived from the two ephemerides proposed by \cite{salisbury_etal_2021} were nearly identical, concluding that this favored the linear ephemeris due to no detectable change in orbital period.

In this study, I revisit the orbital ephemerides for WASP-52b using an extended observational baseline that includes four newly constructed transit light curves obtained in 2025. The refitted ephemerides undergo different uncertainty handling methods to assess the sensitivity of the new models. The published and refitted ephemerides are compared using mean absolute error (MAE), root mean square (RMS), reduced chi-squared ($\chi^2_\mathrm{red}$), and Bayesian Information Criterion (BIC) to evaluate the performance of the linear and quadratic ephemerides over the extended observational baseline.

\section{Observations and Data}\label{sec:data}

\subsection{MicroObservatory}
Four new transit light curves of WASP-52b were obtained using the MicroObservatory Robotic Telescope Network, accessed through the DIY Planet Search interface. Observations of WASP-52b were conducted using Cecilia, a 6-inch (152 mm aperture, 560 mm focal length) Maksutov reflector telescope in the MicroObservatory network located at the Fred Lawrence Whipple Observatory in Amado, Arizona, equipped with a Kodak KAF-1402ME CCD yielding a plate scale of 5.21$^{\prime\prime}$ pixel$^{-1}$ ($2\times2$ binned) and a field of view of $0.96^\circ \times 0.75^\circ$ \citep{fowler}. Images were obtained with an exposure time of 60 s at 3 minute intervals from 21:00 MST to 1:00 MST using a clear optical filter. The observing dates and number of images obtained and retained for analysis are summarized in Table 1.
\begin{table}[h]
    \centering
    \caption{Observation dates and number of images obtained and retained.}
    \begin{tabular}{ccc}
        \toprule
        Date (UTC) & Images Obtained & Images Retained \\
        \midrule
        Aug.\ 31, 2025 & 67 & 64 \\
        Sep.\ 28, 2025 & 73 & 72 \\
        Oct.\ 19, 2025 & 71 & 71 \\
        Oct.\ 26, 2025 & 68 & 68 \\
        \bottomrule
    \end{tabular}
    \label{tab:observations}
\end{table}

Prior to light curve construction, all images were visually inspected. Frames exhibiting poor image quality, including noticeable stellar trailing or cloud contamination, were excluded from further analysis. The remaining images were retained for light curve construction.

\subsection{Exoplanet Transit Database (ETD)}
Transit timing data were retrieved from the Exoplanet Transit Database (ETD) on December 18th, 2025 as a CSV file \citep{poddany}. Only observations assigned ETD Data Quality (DQ) indices of 1 and 2, corresponding to the highest-quality light curves, were retained for analysis. Mid-transit times were converted from $\mathrm{HJD}_{\mathrm{UTC}}$ to $\mathrm{BJD}_{\mathrm{TDB}}$ using the target coordinates of WASP-52 and assuming a geocentric observer location, following the formalism of Eastman, Siverd, and Gaudi (2010). Omitting individual observer site coordinates results in an uncertainty of at most ~20 ms \citep{Eastman2010}, negligible compared to the minute-scale timing precision of the archived and new observations.

\section{Analysis and Results}
\subsection{Constructing transit light curves}\label{subsec:lightcurve}
Images collected from DIY Planet Search were reduced and analyzed using the built-in photometry tool, and the image headers and relative brightnesses were exported as a CSV file. Timestamps in the image headers were parsed into $\mathrm{UTC}$ times and converted to $\mathrm{MJD}_{\mathrm{UTC}}$. Photometric uncertainties were estimated by calculating the standard deviation of the out-of-transit flux for each light curve. Light curves were fitted using EXOTIC \citep{zellem} with nested sampling via Ultranest \citep{Buchner2021}. Priors were adopted from \cite{salisbury_etal_2021} and limb-darkening coefficients were generated using the ATLAS stellar atmosphere models \citep{claret} in ExoTETHyS \citep{morello20} with the Claret four-parameter limb-darkening law, adopting the Kepler bandpass as the closest approximation to the Clear band filter used by MicroObservatory.

\begin{table}[h]
\centering
\caption{Fixed and free parameters used in the EXOTIC light-curve fits. Values are adopted from \cite{salisbury_etal_2021}.}
\label{tab:fit_params}
\begin{tabular}{lcc}
\toprule
Parameter & Symbol & Value / Bounds \\
\midrule
Planet-to-star radius ratio & $R_p/R_s$ & 0.1625 (initial), [0.05, 0.25] \\
Mid-transit time & $T_{\mathrm mid}$ & $T_{0,\mathrm prior} \pm 0.02$ d \\
Inclination & $i$ & 84.9\textdegree\ (initial), [80\textdegree, 90\textdegree] \\
Semi-major axis ratio & $a/R_s$ & 6.91 \\
Orbital period & $P$ & 1.749781 d \\
Eccentricity & $e$ & 0.048 \\
Argument of periastron & $\omega$ & 85\textdegree \\
Effective temperature & $T_{\mathrm eff}$ & 5017 K \\
Surface gravity & $\log g$ & 4.52 \\
Metallicity & [Fe/H] & 0.13 \\
Limb-darkening coeff. $u_0$ & $u_0$ & 0.516 \\
Limb-darkening coeff. $u_1$ & $u_1$ & $-$0.200 \\
Limb-darkening coeff. $u_2$ & $u_2$ & 0.852 \\
Limb-darkening coeff. $u_3$ & $u_3$ & $-$0.373 \\
\bottomrule
\end{tabular}
\end{table}
During light curve fitting, the planet-to-star radius ratio, mid-transit time, and inclination were allowed to vary freely, with bounds listed in Table 2. All remaining orbital and stellar parameters were held fixed at values adopted from \cite{salisbury_etal_2021}. Additionally, no airmass correction was applied.

The fitted mid-transit time from EXOTIC, expressed as an offset in $\mathrm{MJD}_{\mathrm{UTC}}$ relative to the first image of the night, was added to the $\mathrm{MJD}_{\mathrm{UTC}}$ of the first image. This value was then converted into $\mathrm{BJD}_{\mathrm{TDB}}$ using the coordinates of WASP-52 and the Fred Lawrence Whipple Observatory. As the conversion to $\mathrm{BJD}_{\mathrm{TDB}}$ requires only deterministic corrections, the fitted uncertainty on $T_{mid}$ from EXOTIC was retained unchanged for the converted mid-transit time.

\begin{figure}[htbp]
\centering
\begin{subfigure}{0.48\textwidth}
    \raggedleft
    \includegraphics[width=0.9\textwidth]{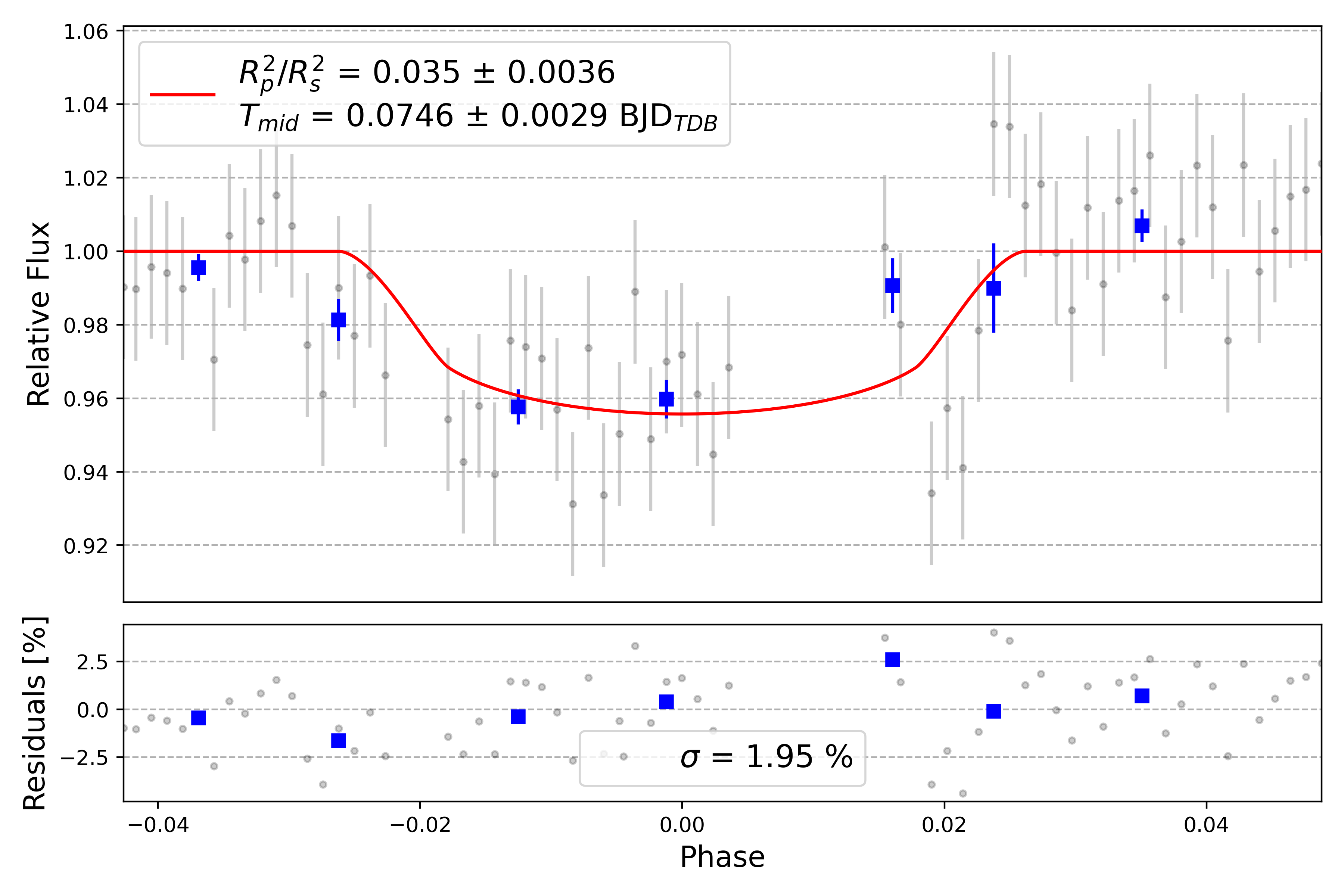}
    \caption{Light curve on 8-31-25.}
\end{subfigure}
\hfill
\begin{subfigure}{0.48\textwidth}
    \raggedleft
    \includegraphics[width=0.8\textwidth]{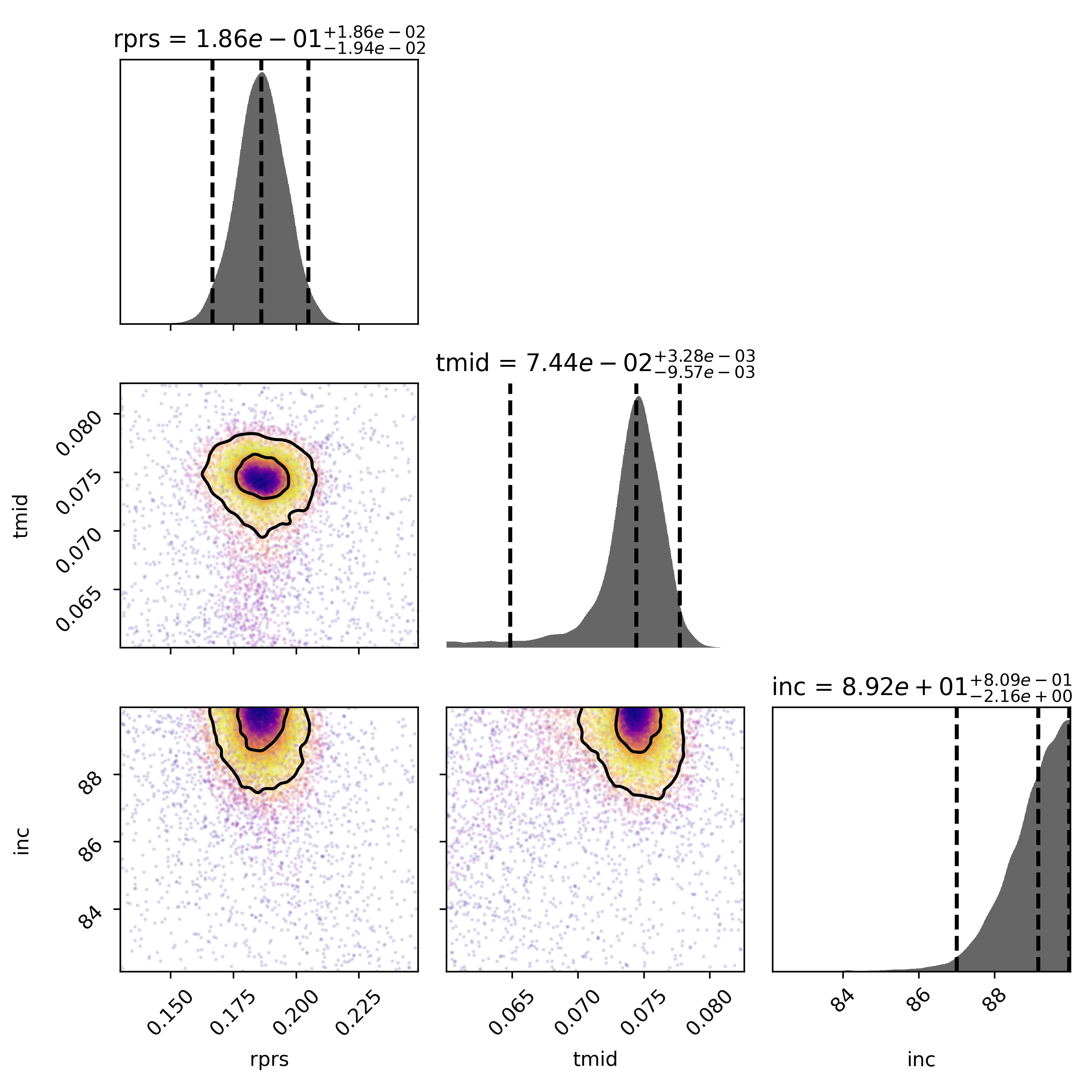}
    \caption{Corner plot of $R_p/R_*$, mid-transit time, and inclination on 8-31-25.}
\end{subfigure}
\caption{Figures showing the light curve and corner plot of WASP-52b on 8-31-25.}
\end{figure}

\begin{figure}[htbp]
\centering
\begin{subfigure}{0.48\textwidth}
    \raggedleft
    \includegraphics[width=0.9\textwidth]{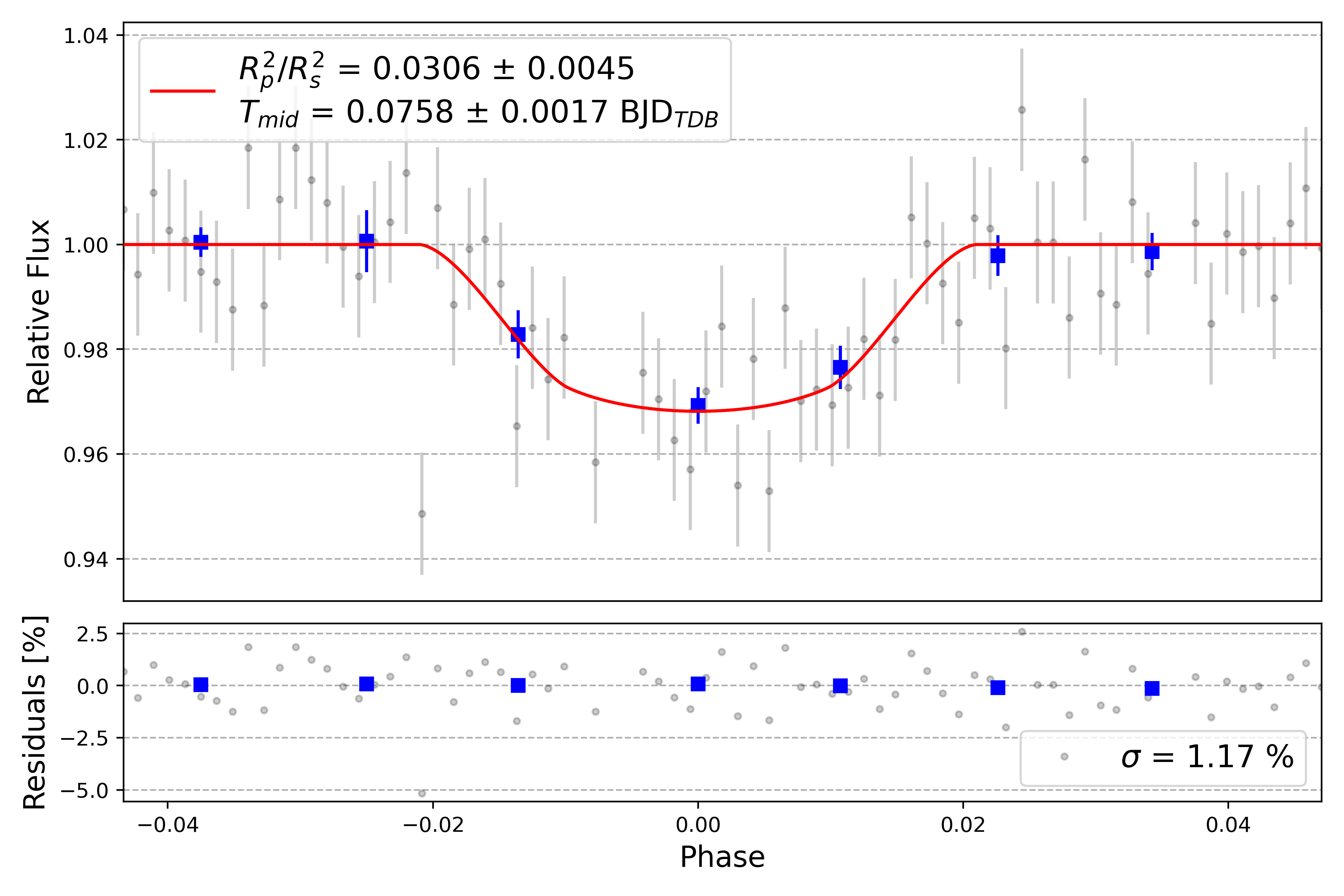}
    \caption{Light curve on 9-28-25.}
\end{subfigure}
\hfill
\begin{subfigure}{0.48\textwidth}
    \raggedleft
    \includegraphics[width=0.8\textwidth]{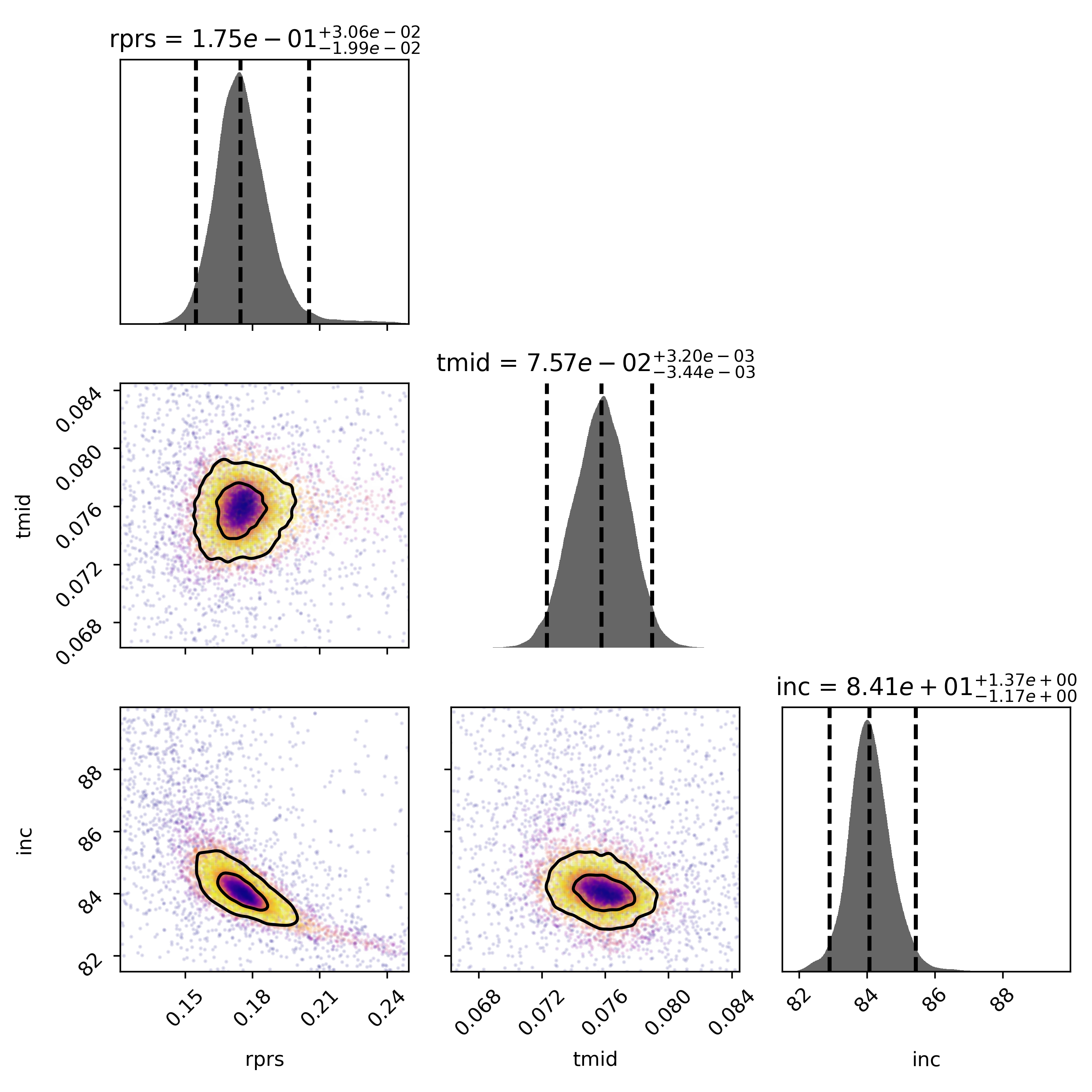}
    \caption{Corner plot of $R_p/R_*$, mid-transit time, and inclination on 9-28-25.}
\end{subfigure}
\caption{Figures showing the light curve and corner plot of WASP-52b on 9-28-25.}
\end{figure}

\begin{figure}[htbp]
\centering
\begin{subfigure}{0.48\textwidth}
    \raggedleft
    \includegraphics[width=0.9\textwidth]{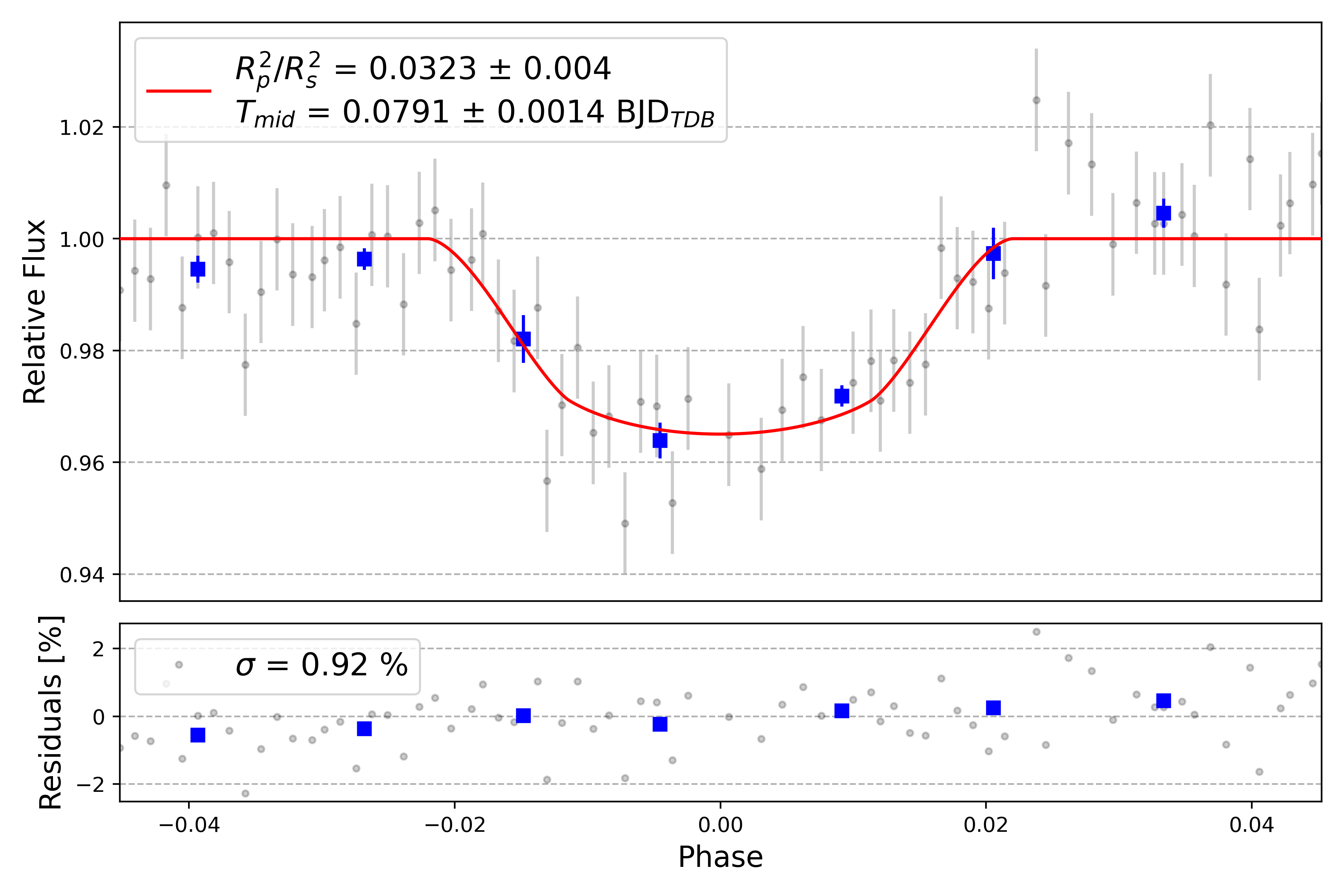}
    \caption{Light curve on 10-19-25.}
\end{subfigure}
\hfill
\begin{subfigure}{0.48\textwidth}
    \raggedleft
    \includegraphics[width=0.8\textwidth]{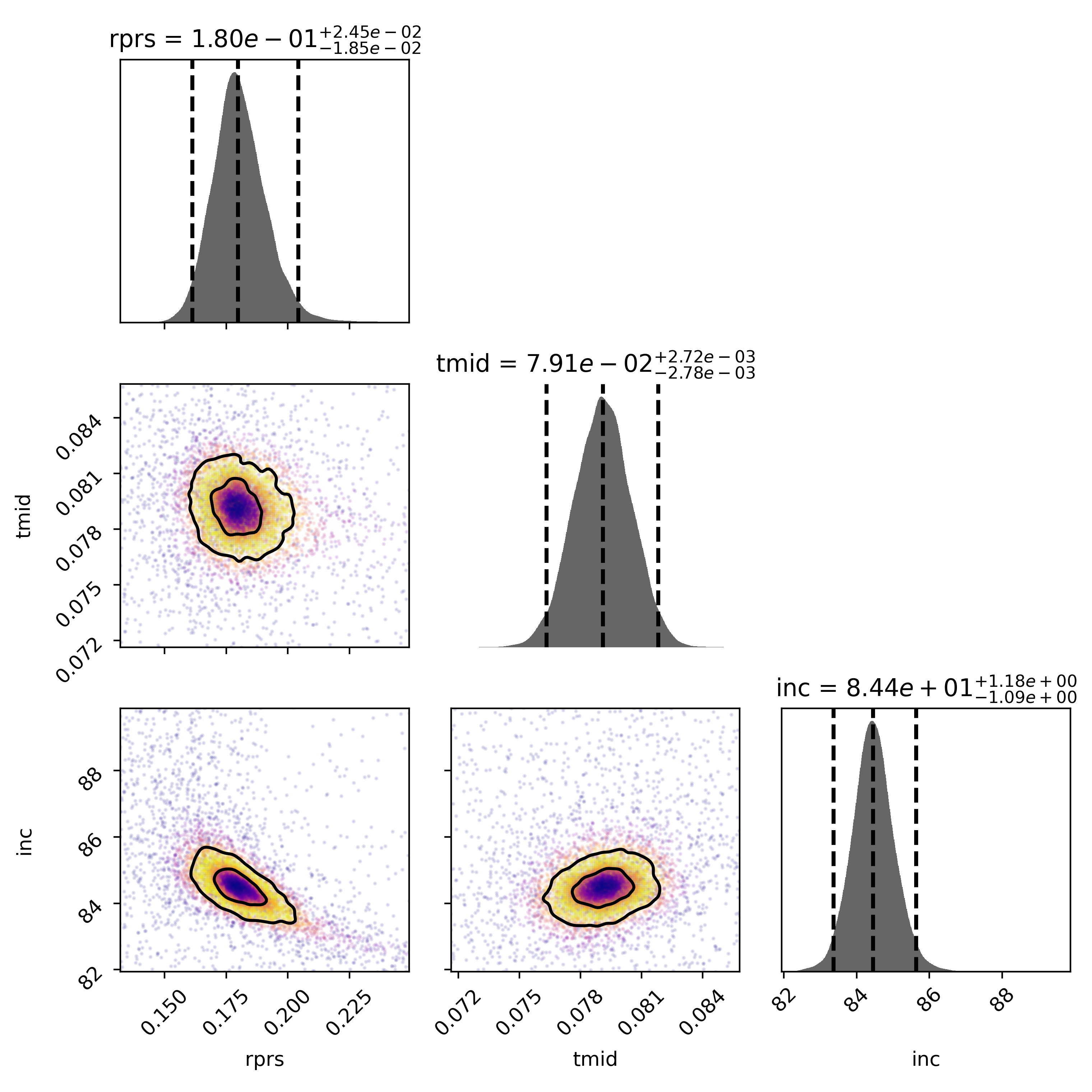}
    \caption{Corner plot of $R_p/R_*$, mid-transit time, and inclination on 10-19-25.}
\end{subfigure}
\caption{Figures showing the light curve and corner plot of WASP-52b on 10-19-25.}
\end{figure}

\begin{figure}[htbp]
\centering
\begin{subfigure}{0.48\textwidth}
    \raggedleft
    \includegraphics[width=0.9\textwidth]{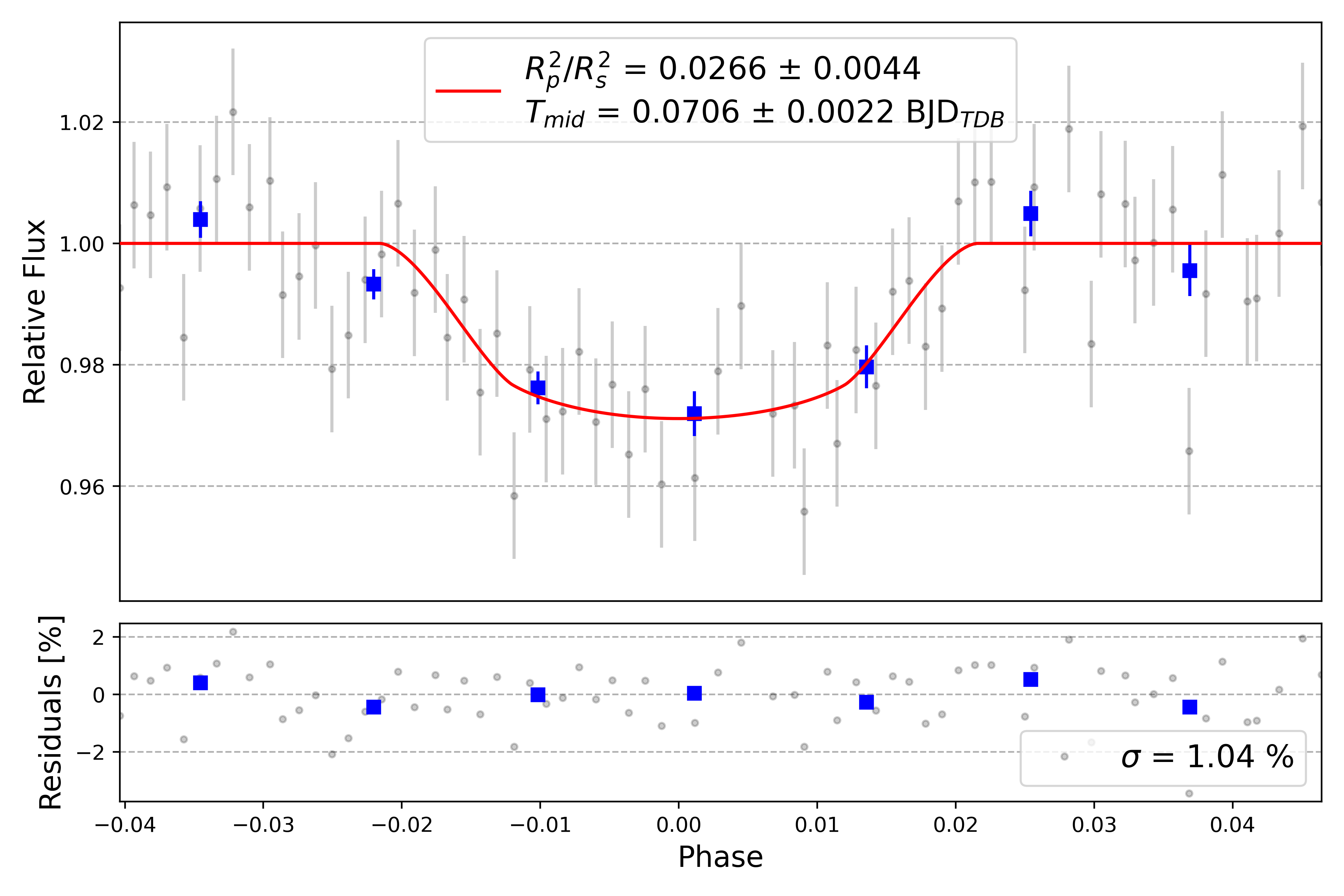}
    \caption{Light curve on 10-26-25.}
\end{subfigure}
\hfill
\begin{subfigure}{0.48\textwidth}
    \raggedleft
    \includegraphics[width=0.8\textwidth]{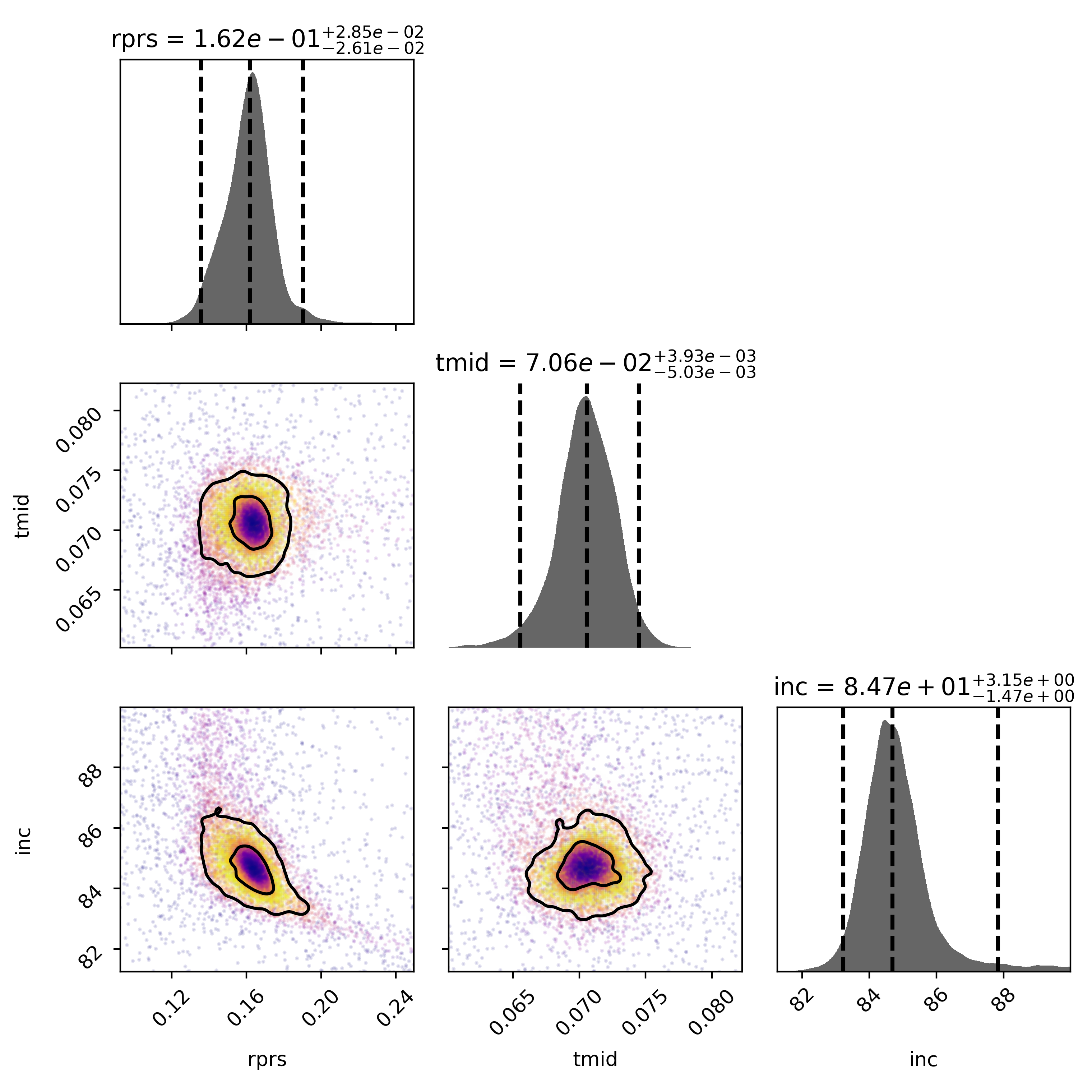}
    \caption{Corner plot of $R_p/R_*$, mid-transit time, and inclination on 10-26-25.}
\end{subfigure}
\caption{Figures showing the light curve and corner plot of WASP-52b on 10-26-25.}
\end{figure}
\FloatBarrier
Figures 1--4 show the transit light curves for the four latest observations, with the best-fit model (left panel), and the posterior distributions of $R_p/R_*$, mid-transit time, and inclination obtained from nested sampling (right panel). Gray points show individual measurements from MicroObservatory, while blue points are the averaged value.

The transit light curve of WASP-52b observed on 8-31-25 (Figure 1) does not fully cover the transit. As a result, the residual of the best-fit light curve is approximately 2\%, larger than of the other nights ($\sim$1\%). The higher scatter present during that observation was most likely the cause of the parameters showing noticeably different fits from other nights, particularly the inclination. Tightening priors does little to recover more accurate parameters, but the night's mid-transit time remains within the range of values for the other transits, although its posterior distribution exhibits a larger lower-side uncertainty. Therefore, instead of imposing overly strict priors, we retain this night's mid-transit time for O--C analysis with its larger uncertainty.

\subsection{Ephemerides models}\label{subsec:analysis}
As conversion to $\mathrm{BJD}_{\mathrm{TDB}}$ from $\mathrm{HJD}_{\mathrm{UTC}}$ involves deterministic corrections, the reported uncertainties in $\mathrm{HJD}_{\mathrm{UTC}}$ from ETD remained unchanged for the converted mid-transit time. Archived mid-transit times from ETD and mid-transit times from the four new light curves were used for both of the ephemerides below to compute Epoch (E), an integer that represents the number of transits since the $T_{0}$, which were rounded to the nearest integer. This epoch was then used to calculate the predicted mid-transit time and the O–C value. 
\newline

\noindent The linear ephemeris from \cite{salisbury_etal_2021} is given below, where $d$ represents days.
\begin{equation}
T_C(\mathrm{BJD}_{\mathrm{TDB}})=2455793.681914(141) + 1.749781099(126)d \times E
\end{equation}
The quadratic ephemeris from \cite{salisbury_etal_2021} is given by:
\begin{equation}
T_C(\mathrm{BJD}_{\mathrm{TDB}})=2455793.680977(141) + 1.749783241(177)d \times E + (-2.14 \pm 0.24) \times 10^{-9}d \times E^2
\end{equation}

\noindent The quadratic ephemeris has an extra parameter that models for orbital decay.
\newline

The converted mid-transit times and uncertainties were then concatenated with those from the four new light curves. Mean absolute error (MAE) and root mean square (RMS) were calculated using every data point. However, as ETD did not report uncertainties for every point, $\chi^2_{red}$ was calculated using only points with uncertainties while the others were masked. Thus, 148 points were used for MAE and RMS and 147 points were used for $\chi^2_{red}$. The Bayesian Information Criterion (BIC) was calculated using the standard least-squares form where $k$ is the number of free parameters and $n$ is the number of points used: 
\begin{equation}
\mathrm{BIC}=\chi^2+k\ln(n)
\end{equation}
The least-squares form was used over the residual-sum-of-squares (RSS) form as the latter assumes uniform measurement uncertainties, thus treating each residual with an equal weight. As the reported uncertainty varies considerably across sources, the least-squares form was used with an excluded point instead of the RSS form.

\subsection{Refining ephemerides models}\label{subsec:analysis2}
Bootstrapping was used to refine both ephemerides via case-resampling. Unweighted bootstrapping was used; in each of the 50,000 iterations, N = 148 pairs of epoch and mid-transit time were drawn with replacement, with the linear and quadratic polynomials fit to the resampled data via ordinary (unweighted) least-squares. This yielded the ephemeris coefficients ($T_0$, $P$, and, for the quadratic model, the period-change term), where the mean and standard deviation were taken as a refined estimate and its uncertainty.

This procedure was redone using two additional approaches: inverse-uncertainty weighting and Huber-loss regression, to examine how sensitive the refined coefficients and model comparisons are to the treatment of measurement uncertainty and residual outliers.

Inverse-uncertainty weighted bootstrapping, equivalent to minimizing $\chi^2$ rather than the unweighted residual sum of squares, was used. Because one point lacked a reported uncertainty from ETD, this analysis used the N=147 point sample. Similarly to the unweighted case, N = 147 pairs of epoch and mid-transit times were drawn with replacement for each of the 50,000 iterations, and linear and quadratic ephemerides were fit to the resampled data, yielding the same set of coefficients as above, with each point weighted by the inverse of its reported uncertainty. Again, the mean and standard deviation of each resulting coefficient were taken as the refined estimate and its uncertainty.

Huber-loss regression, which reduces to ordinary least-squares for residuals smaller than the Huber threshold $k$ but weights larger residuals linearly, was used with the unweighted bootstrapping \citep{huber}. The median absolute deviation (MAD) of approximately 0.00113 days was used as $k$. Similarly to the unweighted bootstrapping, N = 148 pairs of epoch and mid-transit time were drawn with replacement, with the linear and quadratic polynomials fit to the resampled data via Huber-loss regression. The mean and standard deviation were taken as a refined estimate and its uncertainty for the same set of coefficients as above. Additionally, to test the sensitivity of $k$, it was swept from a range of 0.001 to 0.03 days, including specific tests with $k$ 3 times the MAD and 0.005.

\begin{table}[h]
    \centering
    \caption{Goodness-of-fit statistics for the published \citep{salisbury_etal_2021} and refitted (unweighted and inverse-uncertainty-weighted) linear and quadratic ephemerides, evaluated against the combined ETD and new light-curve dataset. $q$ is the quadratic (period-change) coefficient; the published value is as reported in \citet{salisbury_etal_2021}, and refitted values are bootstrap means with bootstrap standard deviations as $\sigma_q$. $q/\sigma_q$ gives the significance of each detection.}
    \resizebox{\textwidth}{!}{%
    \begin{tabular}{lccccccc}
        \toprule
        Model & MAE & RMS & $\chi^2$ & $\chi^2_\nu$ & BIC & $q$ ($10^{-9}$) & $q/\sigma_q$ \\
        \midrule
        Published Quadratic  & 0.00450 & 0.00594 & 24529.35 & 170.343 & 24544.32 & $-2.140 \pm 0.240$ & $-8.92$ \\
        Published Linear     & 0.00199 & 0.00277 & 4405.22  & 30.381  & 4415.20  & --                 & --     \\
        \addlinespace
        Refitted Quadratic (Unweighted)  & 0.00133 & 0.00218 & 2386.92 & 16.576 & 2401.90 & $-0.923 \pm 0.328$ & $-2.81$ \\
        Refitted Linear (Unweighted)     & 0.00130 & 0.00224 & 2389.19 & 16.477 & 2399.17 & -- & -- \\
        \addlinespace
        Refitted Quadratic (Weighted)    & 0.00129 & 0.00220 & 2325.35 & 16.148 & 2340.32 & $-0.495 \pm 0.282$ & $-1.75$ \\
        Refitted Linear (Weighted)       & 0.00130 & 0.00224 & 2383.47 & 16.438 & 2393.45 & -- & -- \\
        \bottomrule
    \end{tabular}%
    }
    \label{tab:ephemeris_stats}
\end{table}

Table 3 shows the fit statistics and the quadratic coefficient of the published ephemerides, the unweighted refitted ephemerides, and the inverse-uncertainty weighted refitted ephemerides. 

Below are the unweighted quadratic and linear ephemerides:
\begin{equation}
T_C(\mathrm{BJD}_{\mathrm{TDB}})
=
2455793.680528(723)
+
1.749783887(1093)d \times E
+
(-9.226 \pm 3.280) \times 10^{-10}d \times E^2
\end{equation}
\begin{equation}
T_C(\mathrm{BJD}_{\mathrm{TDB}})
=
2455793.682380(369)
+
1.749780899(215)d \times E
\end{equation}
Below are the inverse-uncertainty weighted quadratic and linear ephemerides:
\begin{equation}
T_C(\mathrm{BJD}_{\mathrm{TDB}})
=
2455793.681535(685)
+
1.749782362(950)d \times E
+
(-4.946 \pm 2.818) \times 10^{-10}d \times E^2
\end{equation}
\begin{equation}
T_C(\mathrm{BJD}_{\mathrm{TDB}})
=
2455793.682475(322)
+
1.749780806(192)d \times E
\end{equation}
The quadratic ephemeris derived from inverse-uncertainty weighting (Eq. 6) has a low statistical significance of the quadratic coefficient ($\approx1.75 \sigma$), perhaps resulting from the increased influence from outlier points with small uncertainties.
\begin{figure}[htbp]
    \centering
    \includegraphics[width=0.65\linewidth]{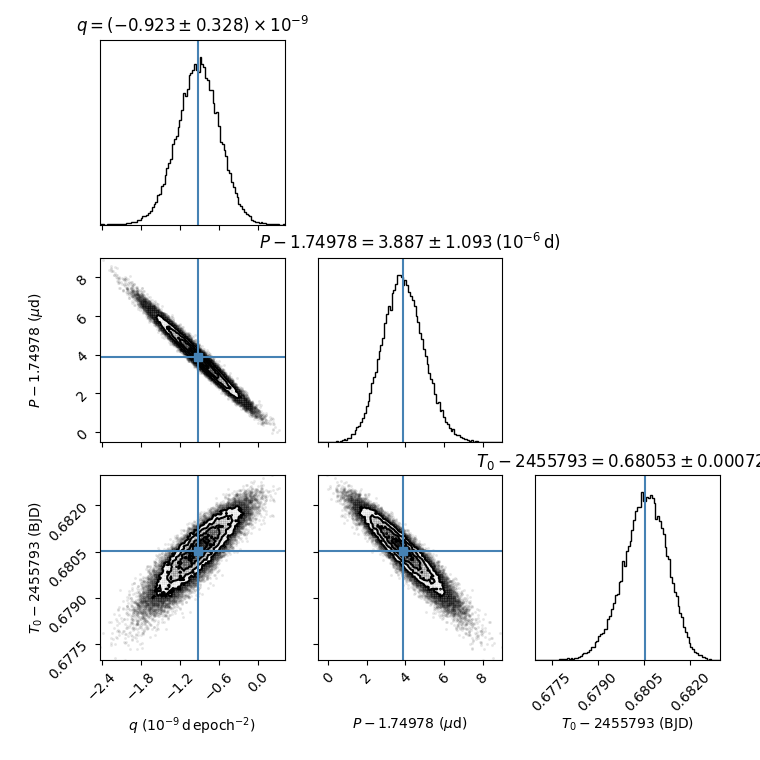}
    \caption{Cornerplot of unweighted bootstrap posterior for refitted quadratic ephemeris coefficients $(q, P, T_0)$. Blue cross-hairs mark the bootstrap mean of each coefficient. Shows a strong anti-correlation $(r=-0.982)$ between $q$ and period terms, as expected for a quadratic ephemeris fit.}
    \label{fig:cornerplotbootstrap}
\end{figure}
\FloatBarrier
\begin{figure}[ht]
    \centering
    \includegraphics[width=0.62\linewidth]{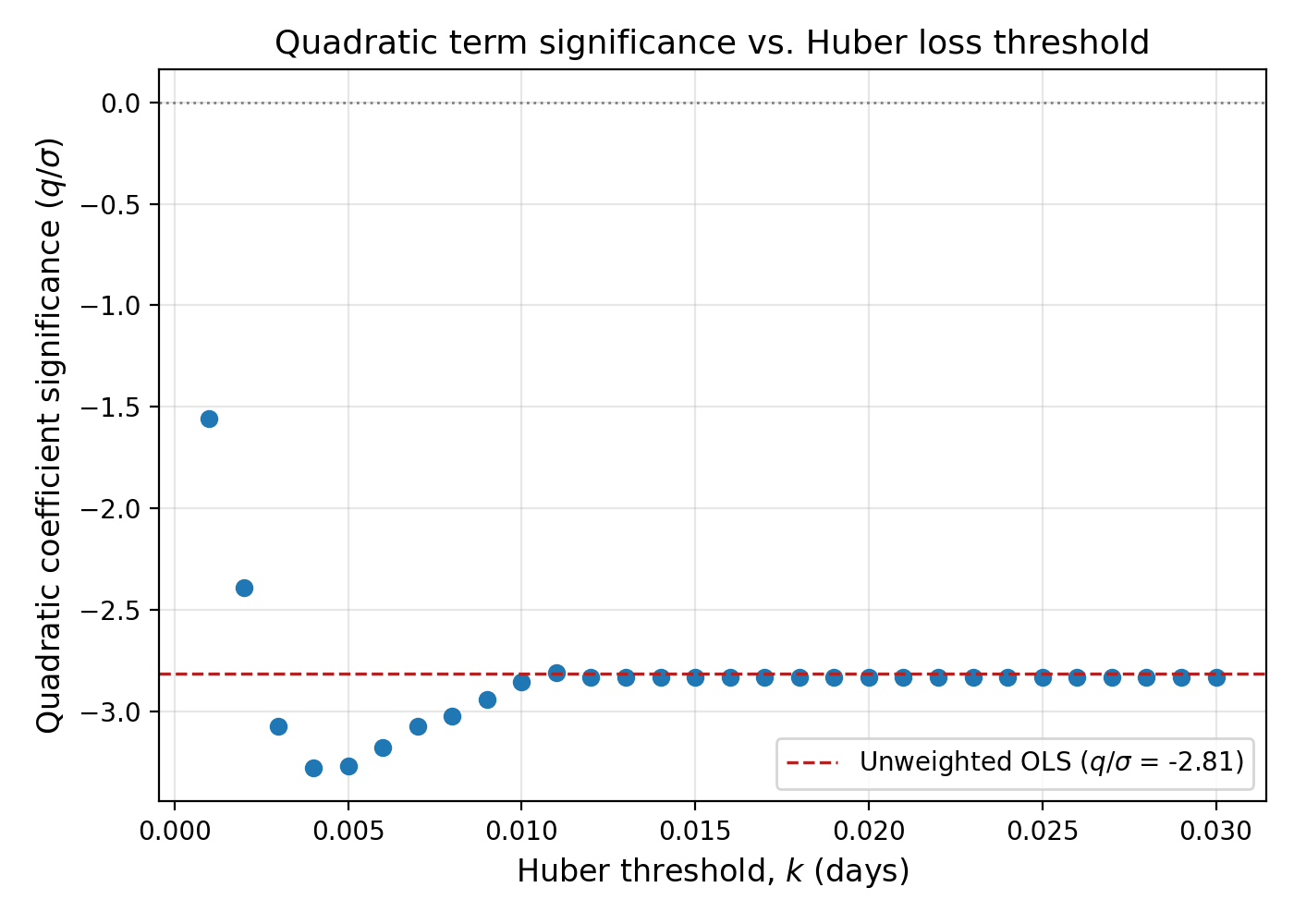}
    \caption{Significance of bootstrapped quadratic coefficient $(q/\sigma_q)$ as a function of the Huber loss threshold $k$, swept from 0.001-0.030 days in 0.001 day intervals.}
    \label{fig:hubercurve}
\end{figure}
\FloatBarrier

The fit statistics and the quadratic coefficients of the unweighted Huber loss bootstrap with varying $k$ values are presented below in Table 4.

\begin{table}[htbp]
    \centering
    \caption{Sensitivity of the unweighted, Huber-loss-robust bootstrap results to the choice of $k$: the median-absolute-deviation (MAD) estimate, $3\times$ MAD, and a fixed threshold of 0.005 days. $q$ is the quadratic coefficient, and $q/\sigma_q$ its significance.}
    \resizebox{\textwidth}{!}{%
    \begin{tabular}{lcccccccc}
        \toprule
        Model & $k$ (days) & MAE & RMS & $\chi^2$ & $\chi^2_\nu$ & BIC & $q$ ($10^{-9}$) & $q/\sigma_q$ \\
        \midrule
        Huber Quadratic (MAD)      & 0.00113 & 0.00128 & 0.00220 & 2328.88 & 16.173 & 2343.85 & $-0.422 \pm 0.241$ & $-1.75$ \\
        Huber Linear (MAD)         & 0.00113 & 0.00130 & 0.00225 & 2389.37 & 16.478 & 2399.35 & --                 & --     \\
        \addlinespace
        Huber Quadratic ($3\times$MAD) & 0.00340 & 0.00131 & 0.00218 & 2351.59 & 16.331 & 2366.57 & $-0.797 \pm 0.253$ & $-3.15$ \\
        Huber Linear ($3\times$MAD)    & 0.00340 & 0.00130 & 0.00224 & 2384.18 & 16.443 & 2394.16 & --                 & --     \\
        \addlinespace
        Huber Quadratic (0.005)    & 0.00500 & 0.00132 & 0.00218 & 2366.73 & 16.436 & 2381.70 & $-0.870 \pm 0.266$ & $-3.27$ \\
        Huber Linear (0.005)       & 0.00500 & 0.00130 & 0.00224 & 2385.16 & 16.449 & 2395.14 & --                 & --     \\
        \bottomrule
    \end{tabular}%
    }
    \label{tab:huber_sensitivity}
\end{table}
The bootstrapped posteriors for the unweighted fit (Figure 5) are uni-modal, showing a strong correlation between the quadratic coefficient and period. Figure 6 shows the results of $k$ sweep. At small $k$, large portions of points are down-weighted, suppressing significance and plateauing near $q/\sigma_q\approx-2.8$ for $k>0.010$ days due to it becoming consistent with the unweighted bootstrapping. This indicates that the Huber loss converges to ordinary least-squares rather than isolating a population of outlier points. The O--C analysis of the published ephemerides by \cite{salisbury_etal_2021} and the refitted unweighted ephemerides are shown in Figure 7. Obvious outlier points with small uncertainties remain in the analysis, even after DQ index filtering, likely influencing the bootstrapped ephemerides and the sensitivity in how uncertainties are handled. The published quadratic ephemeris shows a notable systematic deviation as seen in Figure 7(a), demonstrating that the model is no longer a good fit to the extended transit timing baseline.
\FloatBarrier
\begin{figure}[htbp]
    \centering
    \includegraphics[width=1\linewidth]{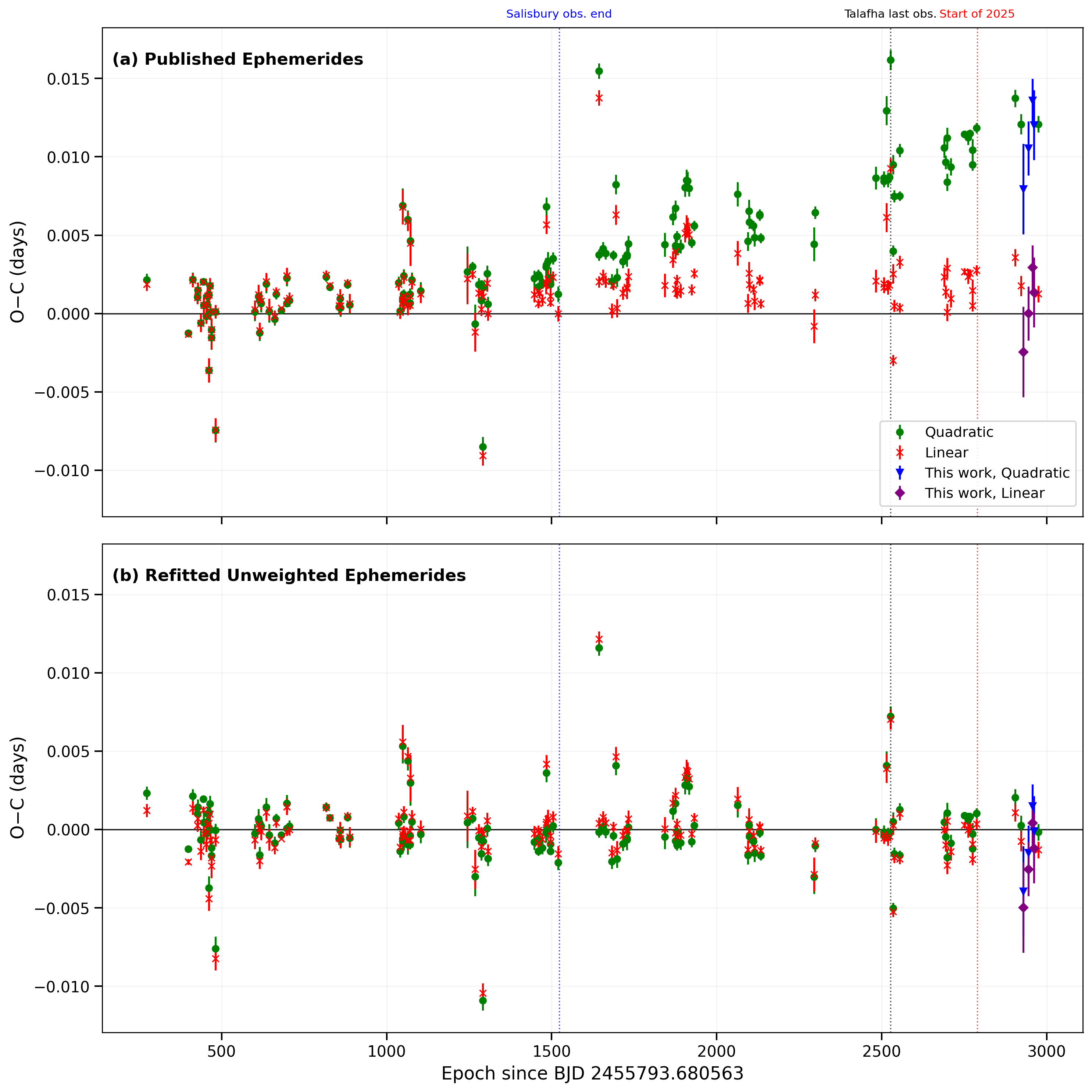}
    \caption{The O--C diagram based on the published ephemerides from \cite{salisbury_etal_2021} (panel (a)) and the refitted unweighted ephemerides (panel (b)). The calculated transit time (C value) is estimated based on the ephemeris present in Section 3.2. Salisbury et al.'s quadratic ephemeris shows a notable systematic deviation from the extended transit data, whereas the refitted ephemerides produce residuals centered closely at zero. This deviation is explained by the fact that the ephemerides from Salisbury et al. were calculated using a smaller number of epochs and then extrapolated to the later epochs. Returning to the observation from August 31, 2025, although its O--C value lies slightly below those of the other nights, its larger uncertainty reduces its statistical influence, and it does not appear to be an obvious outlier in the O--C diagram.}
    \label{fig:finalgraph}
\end{figure}
\FloatBarrier

\section{Discussion}\label{sec:discuss}
\subsection{Previous work by \cite{salisbury_etal_2021}}
The published models by \cite{salisbury_etal_2021} no longer adequately describe the extended transit baseline. When evaluated against the dataset, the published quadratic and linear models yield $\chi^2_{\mathrm{red}}\sim170$ and $\chi^2_{\mathrm{red}}\sim30$, respectively. Notably, comparing the two published models directly, BIC strongly favors the published linear ephemeris over the published quadratic one ($\Delta\mathrm{BIC}=20129$), which implies that the quadratic coefficient reported by \cite{salisbury_etal_2021} poorly describes the extended dataset. The published quadratic coefficient, $q=(-2.14\pm0.24)\,\times\,10^{-9}$, by \cite{salisbury_etal_2021} predicts an orbital decay rate that is substantially faster than what the extended dataset supports, which suggests that the quadratic coefficient was overestimated given the data at the time. \cite{salisbury_etal_2021} noted that the linear and quadratic models could be clearly differentiated beginning with the 2021 season (epoch$\approx$2100). Figure 7(a) confirms this in our extended dataset, showing slight divergence leading up to 2021, with the two published models increasingly diverging following the year. Refitting the ephemerides to the extended dataset, as shown in Figure 7(b), yields significantly smaller $\chi^2_{\mathrm{red}}$ values and a smaller quadratic term, whose precise significance is sensitive to how measurement uncertainties are handled, as discussed in the next section.

\subsection{Elevated $\chi^2$ due to ETD uncertainties}
The persistently high $\chi^2_{\mathrm{red}}$ ($\sim$16.5) even after data quality filtering is an acknowledged limitation in how ETD calculates timing uncertainties. \cite{poddany} states that original photometric errors are typically underestimated and are uniformly rescaled during ETD's fitting to enforce $\chi^2=N-g$, where g is the number of free parameters, for each individual light curve. This fitting fixes the linear limb-darkening coefficient $c_1$ at 0.5 and the impact parameter to a computed/literature value. \cite{poddany} tested this algorithm with HD189733b using data published by \cite{Winn_2007}, finding that the error of their fit was lower than those in the paper where MCMC simulations were used, attributing it to the fixed impact parameter and red noise which they omitted from their calculations. Thus, even with error rescaling, photometric errors can still be underestimated. Furthermore, because this rescaling is a global correction in order to reach an aggregate $\chi^2$ target, it does not differentiate between uncorrelated error and the correlated red noise and is unable to introduce the covariance that arises from this red noise. Thus, the aggregate $\chi^2$ target can be satisfied, while individual timing uncertainties are still underestimated due to red noise, leading to underestimated uncertainties for model parameters, including the mid-transit time. In addition, prominent outliers were present in Figure 7, even with DQ filtering. This can likely be attributed to the fact that the DQ index is based on the transit light curve scatter and sampling density, rather than timing-uncertainty calibration.

\subsection{Refitted models}
The refitted ephemeris coefficients, and the resulting model comparison via BIC, were found to be sensitive to the choice of fitting method. Under the ordinary unweighted least-squares, BIC showed no significant preference over the two models ($\Delta \mathrm{BIC}\approx2.7$), with the quadratic significance at $\approx2.8\sigma$. Inverse-uncertainty weighting produced a strong preference for the quadratic model ($\Delta\mathrm{BIC}\approx-53$), and unweighted Huber loss regression showed a similar preference at small thresholds, with $\Delta\mathrm{BIC}\approx-55$ near the median absolute deviation of the residuals. As $k$ increased, this preference weakened, with the $\Delta\mathrm{BIC}$ approaching the unweighted value as Huber loss regression degraded into ordinary least-squares at large thresholds, where no residuals remained outside the threshold to be down-weighted. The quadratic coefficient's significance rises from $\approx1.75\sigma$ at the smallest threshold to a peak of $\approx3.3\sigma$ at $k\approx0.005$, before settling back at $\approx2.8\sigma$ at larger thresholds, consistent with the unweighted bootstrap result. This intermediate peak in significance is not well explained by the presence of an outlier population (Figure 7 shows no clear separation). One plausible explanation is a temporary imbalance between how partial down-weighting affects the coefficient's mean versus its uncertainty at intermediate thresholds. It should not be interpreted as a sign of evidence for a more precisely constrained decay signal at $k\approx0.005$ days.

Notably, the strong preference for the quadratic model under inverse-uncertainty weighting appears to be sensitive to the small number of outlier points with small uncertainties, which would receive disproportionate weight. This raises the possibility that the inverse-uncertainty weighting is being misled by these few points with underestimated uncertainties. Given this, the unweighted result, despite giving up some statistical information, may be closer to the true significance of the decay term. However, the unweighted least-squares could be diluting a real signal if the majority of points are well calibrated. To distinguish between these two scenarios would require examining the leverage and re-estimating the uncertainty of individual points, as discussed in the previous section. Therefore, neither the unweighted nor weighted result is treated as definitive, and I regard the disagreement between them as an indication that current evidence for orbital decay is not yet robust.

\subsection{Comparison with recent work}
\cite{Kokori_2023} reported a linear ephemeris for WASP-52b using transit observations that included space-based data from the TESS mission. Their ephemeris, $T_C(\mathrm{BJD}_{\mathrm{TDB}})=2456784.057988(68) + 1.74978117(16)d \times E$, agrees relatively well with the unweighted and inverse uncertainty weighted linear ephemerides derived in this work, supporting our conclusions and helping to alleviate some of the concerns regarding the ETD uncertainties. \cite{Kokori_2023} extends the timing baseline from \cite{salisbury_etal_2021}, and our study provides an even further extended baseline beyond Kokori et al.'s, allowing for the models to be evaluated against a longer baseline.

\cite{talafha} concluded that the linear ephemeris was favored over the quadratic one. However, it is worth noting a few key points about their methodology. \cite{talafha} derived the orbital periods of WASP-52b through multiple independent approaches. Individual and filter-folded fits, a TESS-only folded solution, several radial-velocity-only solutions from different archive combinations, and joint photometry+RV fits per filter using EXOFAST. They did not do a single global fit combining all datasets and epochs simultaneously. Their linear-vs-quadratic test, presented in their Table 5, relied on only N=5 new transits, all obtained in a short $\sim5$ week window (Aug. 24 -- Sep. 27), providing minimal leverage for detecting curvature that would only become apparent over a much longer baseline. Notably, their table presents periods that were algebraically solved from reference ephemerides, then averaged. The quadratic coefficients were not fitted to their own data, but taken from literature (with one coefficient, $-3.20\,\times\, 10^{-10}$, being misattributed to \cite{mancini_2017} rather than its actual source, \cite{osturk}). Given that effective orbital decay detections often require long observational baselines and numerous observations \citep{Griffiths} --- of which the authors had access to through their TESS data and extensive decade-plus RV archive, but were not incorporated into this test --- the small sample size and reliance on literature-derived values render this particular conclusion suggestive rather than robust.

\cite{talafha} responded to the comment by \cite{salisbury_etal_2021} "Predicted
transit times for WASP-52b based on both the linear and quadratic ephemerides shows that it should be possible to clearly differentiate between the two models with data from the 2021 observing season". \cite{talafha} concludes that no obvious difference is present between the periods from the linear and quadratic ephemerides and extends the test of Salisbury et al.'s claim to the 2022 and 2023 observing seasons, perhaps due to the limited sample size and narrow time frame of observations being insufficient to demonstrate the divergence Salisbury et al. anticipated. Indeed, Figure 7(a) shows that the initial claim by \cite{salisbury_etal_2021} is correct, with clear divergence beginning before the 2021 season, and well before Talafha et al.'s 2022--2023 observations. 

\section{Conclusions}
This study revisits the published ephemerides of WASP-52b from \cite{salisbury_etal_2021} to compare the two models (linear model without orbital decay and quadratic model with orbital decay) to the extended transit timing baseline and refit new ephemerides with different uncertainty handling methods. Additionally, four new transit light curves are added to this new extended transit timing baseline. O--C analysis was done using these new light curves and archived data from the Exoplanet Transit Database \citep{poddany}. New ephemerides were bootstrapped using ordinary unweighted least-squares fitting, inverse-uncertainty fitting, and Huber loss regression, where the Huber loss threshold $k$ was swept from 0.001--0.030 days to check for a distinct population of outliers. The published ephemerides were found to no longer be a great fit to the extended dataset ($\chi^2_{\mathrm{red}}\approx170$ for the published quadratic model, $\approx30$ for the published linear model). The refitted ephemerides were found to be a much better fit, yet they all still had inflated $\chi^2_{\mathrm{red}}$ values around 16.5; arising from a known limitation of ETD where uncertainties are underestimated \citep{poddany}. Due to the sensitivity of the quadratic coefficient's significance and model comparison based on uncertainty handling methods, neither the unweighted nor weighted result is treated as definitive; the disagreement between them is an indication that current evidence for orbital decay is not yet robust.

The main limitations of this work were underestimated uncertainties from ETD and outliers that remained present even after filtering through the DQ index. These led to the highly inflated $\chi^2$ values and sensitivity of the model comparison to how uncertainties were handled. Future work may quantify the leverage of individual high-residual, low-uncertainty points to test whether they are directly responsible for the model's sensitivity and large $\chi^2$ value, and the quadratic model preference seen under inverse-uncertainty weighting. Uncertainties may also be recalibrated per instrument, or raw light curves reprocessed with a red-noise-aware fitting pipeline, rather than relying on ETD's per-light-curve $\chi^2$ rescaling, helping to place timing uncertainties across the dataset on a more accurate and consistent footing. Additionally, combining archival data from multiple, independent sources, alongside continuous monitoring to extend the transit timing baseline, would further help improve the robustness of future models.

\section{Acknowledgments}
These observations were conducted with MicroObservatory, a robotic telescope network maintained and operated as an educational service by the Center for Astrophysics \textbar{} Harvard \& Smithsonian. MicroObservatory is supported by NASA's Universe of Learning under NASA award number NNX16AC65A to the Space Telescope Science Institute. This publication makes use of data products from Exoplanet Watch, a citizen science project managed by NASA's Jet Propulsion Laboratory on behalf of NASA's Universe of Learning. This work is supported by NASA under award number NNX16AC65A to the Space Telescope Science Institute, in partnership with Caltech/IPAC, Center for Astrophysics \textbar{} Harvard \& Smithsonian, and NASA Jet Propulsion Laboratory.

This study made use of NumPy \citep{numpy}, Matplotlib \citep{Hunter}, corner.py \citep{corner}, and Astropy \citep{astropy:2013, astropy:2018, astropy:2022} Python packages.
\bibliography{bib}{}
\bibliographystyle{apalike}
\end{document}